\documentclass[aps,twocolumn,amsmath,amssymb,superscriptaddress,nofootinbib]{revtex4-2}

\usepackage{array}
\usepackage{subfig}
\setcitestyle{numbers,square}
\usepackage[colorlinks=true, allcolors=blue]{hyperref}
\usepackage{threeparttable}
\usepackage{graphicx}
\usepackage{dcolumn}
\usepackage{bm}
\usepackage{cleveref}
\usepackage{caption}
\usepackage{xcolor}
\usepackage{ragged2e}
\usepackage{multirow}
\usepackage[normalem]{ulem}

\begin{document}

\title{Projected Sensitivity to Lepton Flavor Violating Axions at MACE}

\author{Guihao Lu}
\author{Siyuan Chen}
\author{Shihan Zhao}
\author{Jian Tang}
\email{tangjian5@mail.sysu.edu.cn}

\affiliation{School of Physics, Sun Yat-sen University, Guangzhou, 510275, China}
\affiliation{Platform for Muon Science and Technology, Sun Yat-sen University, Guangzhou, 510275, China}

\author{Lorenzo Calibbi}
\email{calibbi@nankai.edu.cn}
\affiliation{School of Physics, Nankai University, Tianjin, 300071, China}

\begin{abstract}
\noindent
Searches for charged lepton flavor violation (LFV) are powerful probes of physics beyond the Standard Model. In particular, light new physics bosons, such as axions or axion like particles (ALPs), can be produced in the exotic LFV muon decay $\mu^+ \to e^+ a$ within a wide class of new physics scenarios. In this article, we evaluate the sensitivity of the Phase-I run of the proposed Muonium-to-Antimuonium Conversion Experiment (MACE) to this decay mode for an ALP long lived enough to decay outside the detector, thus appearing as missing mass. In order to overcome detector blind spots along the beam axis, we propose a novel triggerless search strategy (based on online reconstruction and histogram filling) employing a Wien Filter to rotate the muon spin. We perform a profile likelihood analysis based on full Geant4 simulations, in which the response parameters of the electromagnetic calorimeter (ECAL) are constrained by simulated calibration uncertainties. We project that, with $10^{14}$ muon decays detected by the ECAL (corresponding to approximately one year of data taking), MACE can reach a 90\% C.L.\ sensitivity on $\mathrm{BR}(\mu^+ \to e^+ a)$ of $6.3\times10^{-8}$, $2.0\times10^{-7}$, $3.0\times10^{-8}$, for a practically massless ALP coupling with, respectively, an isotropic, $V-A$, or $V+A$ current. This translates into lower bounds on the ALP decay constant above $10^{10}$\,GeV, offering a highly competitive approach for exploring ultralight new physics and dark sectors.
\end{abstract}
\maketitle

\section{Introduction}

Searches for charged Lepton Flavor Violation (LFV) are among the most sensitive and cleanest probes of new particles and new interactions beyond those predicted by the Standard Model of particle physics (SM)~\cite{Calibbi:2017uvl,Ardu:2022sbt,Calibbi:2026odp}. The reason is that, although neutrinos are known to undergo flavor oscillations, such effects are suppressed to negligible rates when transmitted to charged leptons.

Because muons are relatively light and have a relatively long lifetime, they can be efficiently produced, transported in high-intensity beams, and stopped before they decay. Hence, LFV processes involving muons are currently the most tightly constrained, and a rich experimental program is underway. Intense muon beams are readily generated by colliding high-power proton beams with a target. These muons can then be stopped in thin targets, allowing them to decay at rest in a clean, well-controlled environment that is ideal for precision searches -- see~\cite{Yuan:2026fil} for a recent overview of present and future landscape of experiments based on muon beams. The MEG~II experiment at PSI is searching for the decay $\mu^+ \to e^+\gamma$ with unprecedented sensitivity~\cite{MEGII:2025gzr}, while the upcoming Mu3e experiment~\cite{Mu3e:2020gyw}, also at PSI, aims to observe the decay $\mu^+ \to e^+ e^+ e^-$, and the COMET experiment~\cite{Kuno:2013mha,COMET:2018auw,Xu:2024btf} at J-PARC and the Mu2e experiment~\cite{Mu2e:2014fns,Bernstein:2019fyh} at FNAL are both going to search for the coherent conversion $\mu^- \to e^-$ in the field of an atomic nucleus.
If LFV effects are induced by heavy new physics (NP) at a scale $\Lambda \gg m_\mu$, this experimental program is sensitive to scales up to $\Lambda \approx 10^7 - 10^8~\mathrm{GeV}$~\cite{Calibbi:2017uvl,Calibbi:2026odp}. However, these decay modes might not be the dominant LFV processes in presence of light, feebly-coupled NP particles.

Light NP possibly related to a light dark sector has recently been the object of a renewed interest in the particle physics community, as a consequence of the non-observation of heavy particles up to the TeV scale at the LHC and the increasingly tight constraints on weakly-interacting massive particle (WIMP) dark matter (DM) at direct and indirect searches. Prototypical examples of such light dark particles are the QCD axion~\cite{Peccei:1977hh,Weinberg:1977ma,Wilczek:1977pj} and, more in general, the (pseudo-) Nambu-Goldstone bosons (PNGBs) originated from the spontaneous breaking of global continuous symmetries at high energies that are often related to open problems of the SM, such as the origin of neutrino masses~\cite{Chikashige:1980ui,Gelmini:1980re,Georgi:1981pg} and of the hierarchical structure of fermion masses and mixing~\cite{Davidson:1981zd,Wilczek:1982rv,Reiss:1982sq,Davidson:1983fy,Chang:1987hz,Berezhiani:1990jj,Berezhiani:1990wn,Ema:2016ops,Calibbi:2016hwq}. Because of their PNGB nature, the resulting pseudoscalar bosons (axions, majorons, familons, etc.), collectively known as ALPs, are naturally light and feebly-coupled, being their interactions suppressed by the symmetry breaking scale. Hence, their observation would shed light on new dynamics way beyond the direct reach of high-energy colliders.

In particular, flavor-violating meson and lepton decays into light ALPs are powerful probes of NP able to reach NP scales of the order of $10^{11}-10^{12}~\mathrm{GeV}$, among the highest accessible in particle physics experiments~\cite{Ziegler:2026kis}.
LFV induced by the ALP couplings to leptons is a natural prediction of a wide range of explicit models~\cite{Calibbi:2020jvd,Feng:1997tn,Hirsch:2009ee,Garcia-Cely:2017oco,Linster:2018avp,Heeck:2019guh,Cheng:2020rla,Sun:2021jpw,Escribano:2021uhf,Herrero-Brocal:2023czw,Calibbi:2025rxn,Biggio:2026gcs}. In the following, we do not commit to a specific model, treating ALP mass and couplings as free parameters. We
 focus on the interactions of a light ALP $a$ with electrons and muons and study the two-body decay $\mu^+\to e^+a$ for an ALP long-lived enough to decay outside the detector,\footnote{For light ALPs with mass $m_a<m_\mu$, this is a generic consequence of the constraints on the strength of its couplings from collider and beam dump experiments~\cite{Ziegler:2026kis}.} thus appearing as missing mass.
Current experimental limits on this process sensitively depend on the mass of the ALP and the chirality of its couplings~\cite{Calibbi:2020jvd}, that is, whether the ALP preferably couples to left-handed (LH) leptons (hence, to a $V-A$ leptonic current) or to right-handed (RH) leptons (corresponding to a $V+A$ current), since this determines the angular distribution of the outgoing monochromatic positrons if the initial muons are polarized. The experiment performed by Jodidio et al.~in 1986 at TRIUMF~\cite{Jodidio:1986mz} employed a highly polarized muon beam to search for forward positrons (that is, emitted in the direction opposite to the $\mu^+$ polarization) with energy close to the kinematic endpoint, $E_e \simeq m_\mu/2$, a region where the SM background from $\mu^+ \to e^+ \nu_e \bar \nu_\mu$ tends to zero. This search still provides the strongest limit on the branching ratio~(BR) of $\mu^+\to e^+a$ in the case of practically massless ALPs -- that is, with a mass below the experimental resolution -- that are either isotropic or mainly coupled to a $V+A$ current: $\textrm{BR}(\mu^+\to e^+a) < 2.6\times 10^{-6}$ at 90\% C.L.\ For ALPs coupling mainly to $V-A$ currents, the limits are weaker because of the anisotropy of $\mu^+\to e^+a$ mimics that of the background process $\mu^+ \to e^+ \nu_e \bar \nu_\mu$. The TWIST experiment~\cite{Bayes:2014lxz}, also performed at TRIUMF, searched for a bump on the standard three-body $e^+$ momentum distribution (the so-called Michel spectrum), yielding the best limit to date, $\textrm{BR}(\mu^+\to e^+a) < 5.8\times 10^{-5}$ (90\% C.L.), for the $V-A$ scenario with $m_a \lesssim 20~\mathrm{MeV}$.

The above quoted limits were obtained using, respectively, $1.8\times 10^7$ (Jodidio et al.)~and $5.8\times 10^8$ (TWIST) polarized $\mu^+$ stopped on target. The current LFV experiments are designed to work with beams of $10^7-10^8~\mu^+/\mathrm{s}$ (PSI) and $10^9/10^{10}~\mu^-/\mathrm{s}$ (J-PARC/FNAL)~\cite{Yuan:2026fil}. This enormous statistics should help overcome the systematic limitations of searches for an invisible ALP. Hence, the latter will provide these experiments with a concrete physics case beyond their target measurements. Several proposals have been put forward to search for $\mu^\pm \to e^\pm a$ in upcoming LFV muon experiments, which typically require some modifications of the original experimental setups.
One idea involves adding a forward calorimeter to MEG~II in order to perform a search similar to Jodidio et al.~\cite{Calibbi:2020jvd}, while another suggests a dedicated trigger to search for the three-body radiative decay $\mu^+ \to e^+ a \gamma$ at the same facility~\cite{Jho:2022snj}. At Mu3e, it has been shown that one can use online-reconstructed short-track momentum histograms to search for $\mu^+ \to e^+ a$~\cite{Perrevoort:2018okj,Perrevoort:2018ttp}, alongside a separate proposal targeting the final state $\mu^+ \to e^+e^-e^+ a $ via the internal conversion of a virtual photon into an $e^+e^-$ pair~\cite{Knapen:2023zgi}. For COMET and Mu2e, it was proposed to exploit calibration data with positive muon beams to detect an excess over the Michel spectrum~\cite{Hill:2023dym}, as well as to enlarge the signal window for $\mu^-\to e^-$ conversion to include ALP production, at the price of handling a large Michel background rate of about $100~\mathrm{kHz}$~\cite{Xing:2022rob}. These proposed searches should be able to reach a sensitivity of the order $\textrm{BR}(\mu^+\to e^+a) \approx 10^{-8}$ corresponding to an ALP decay constant/NP scale $f_a \approx 10^{10}~\mathrm{GeV}$.
The aim of the present work is to assess how MACE situates within this experimental landscape.

MACE~\cite{Bai:2024skk} is a next-generation
charged lepton flavor violation experiment currently in the design and development stage in China.
MACE is designed as a staged experimental program. In its ultimate Phase-II
configuration, the primary physics goal is to search for LFV in the muonium to antimuonium conversion process
$M \to \bar{M}$ (corresponding to $\Delta L_\mu = -\Delta L_e = 2$) with a sensitivity exceeding by several orders of magnitude the current
limit set more than twenty years ago by the MACS experiment~\cite{Willmann:1998gd}. The Phase-I stage will also focus on other LFV processes, such as
$\mu^+ \to e^+ \gamma \gamma$, $M \to \gamma \gamma$, and ALP searches. In the following, we propose a novel triggerless search strategy that uses online reconstruction and histogram filling, based on a special configuration of MACE tailored to search for ALPs in $\mu^+ \to e^+ a$, which employs a Wien Filter to rotate the muon spin and overcome blind spots along the beam axis. Performing a full simulation, we evaluate the sensitivity of such a proposal with the expected event sample corresponding to about one year of data taking during MACE Phase-I. 

The rest of the paper is organized as follows. In Section~\ref{sec:pheno}, we review the ALP interactions with leptons and present the relevant expressions for the LFV decay rates. Section~\ref{sec:detector} describes the MACE detector, the Wien Filter and the ECAL response model. Section~\ref{sec:analysis_strategy} presents the simulation and the profile likelihood analysis. Section~\ref{sec:systematics} reports a simulation-based study of the systematic uncertainties, a preliminary calibration strategy, and MACE estimated sensitivity. In Section~\ref{sec:discussion}, the projected limits are converted into bounds on the ALP parameters and compared with other proposed searches. Section~\ref{sec:concl} presents our conclusions.

\section{Theoretical Framework and LFV muon decay into ALP}
\label{sec:pheno}

The ALP interactions with SM leptons can be in general written in terms of dimension-five operators involving vector ($V$) and axial-vector ($A$) currents (see e.g.~\cite{Calibbi:2020jvd,Feng:1997tn}):
\begin{align}
\label{eq:ALP-Lag}
\mathcal{L}_{a\ell\ell} = &\,\sum_\alpha \, \frac{\partial^\mu a}{2f_a} C^A_{\ell_\alpha \ell_\alpha}\, \overline \ell_\alpha \gamma_\mu \gamma_5 \ell_\alpha \,+ \\
&\,\sum_{\alpha \neq \beta} \, \frac{\partial^\mu a}{2f_a} \left(C^V_{\ell_\alpha \ell_\beta}\, \overline \ell_\alpha \gamma_\mu \ell_\beta + C^A_{\ell_\alpha \ell_\beta}\, \overline \ell_\alpha \gamma_\mu \gamma_5\ell_\beta \right)\,,\nonumber
\end{align}
where $\ell_\alpha$, $\ell_\beta$ denote charged leptons ($\ell_{\alpha,\,\beta} = e,\,\mu,\,\tau$), $f_a$ is an energy scale (also known as the ``ALP decay constant'') associated with the spontaneous breaking of the underlying global symmetry, and $C^{V,A}_{\ell_\alpha\ell_\beta}$ are hermitian matrices in flavor space containing dimensionless coupling constants (defined in the basis where the charged lepton mass matrix is diagonal).\footnote{The flavor-conserving vector couplings $C^V_{\ell_\alpha\ell_\alpha}$ are unphysical as they can always be reabsorbed by field redefinitions, see e.g.~\cite{Ziegler:2026kis}.}
Here we consider these couplings as free parameters, but our results can be readily applied to specific models where they are generally calculable~\cite{Calibbi:2020jvd}.

In the following, we are mostly interested in the flavor-violating ALP couplings to electrons and muons:
\begin{align}
\mathcal{L}_{a e\mu} = \frac{\partial^\mu a}{2f_a} \left(C^V_{\mu e} \, \overline \mu \gamma_\mu e + C^A_{\mu e}\, \overline \mu \gamma_\mu \gamma_5 e\right) + \text{h.c.}\,,
\label{eq:ALP-mue}
\end{align}
while the other interactions in Eq.~\eqref{eq:ALP-Lag} might be also present without affecting the observable effects we are interested in. For a light ALP with $m_a < m_\mu - m_e$ (a hypothesis naturally consistent with its PNGB nature), the above interactions are responsible for the LFV decay of a muon into an electron and an on-shell ALP:
\begin{align}
\Gamma(\mu^\pm \to e^\pm a) \simeq \frac{1}{64\pi}\frac{m^3_{\mu}}{f_a^2}\left(|C^V_{\mu e}|^2+|C^A_{\mu e}|^2\right) \left(1-\frac{m^2_a}{m^2_{\mu}}\right)^2,
\label{eq:BRmue}
\end{align}
where we neglected the electron mass, which is an excellent approximation given that $m_\mu \approx 207\,m_e$.

Being the ALP invisible, this process gives rise to a signal comprising missing mass and a single monochromatic electron (or, as is the case of MACE, positron) with energy
\begin{align}
E_e = \frac{m_\mu}{2} \left(1 + \frac{m_e^2 - m_a^2}{m_\mu^2}\right)\,,
\label{eq:peakE}
\end{align}
clearly corresponding to $E_e \approx m_\mu /2$ for a practically massless ALP.

As mentioned in the introduction, a crucial feature of the signal (strongly affecting the experimental limits) is its possible anisotropy that is a consequence of the chirality of the couplings and the polarization of the decaying muons. This can be appreciated by looking at the differential decay rate that, for positive muons, reads

\begin{align}
\label{eq:BRmue-diff}
 \frac{{\rm d} \Gamma(\mu^+\to e^+ a)}{{\rm d} \cos\theta} \simeq \frac{1}{128\pi}\frac{m^3_{\mu}}{f_a^2} \left(1-\frac{m^2_a}{m^2_{\mu}}\right)^2 \times \\
 \bigg[|C^V_{\mu e}|^2+|C^A_{\mu e}|^2 + 2 P_\mu \cos\theta \, {\rm Re}\left(C^V_{\mu e} C^{A\,*}_{\mu e}\right) \bigg],
\nonumber
\end{align}
where $P_\mu$ is the polarization of the decaying muon.
So-called ``surface muons'' (produced by pions decaying approximately at rest on the surface of the production target as $\pi^+ \to \mu^+ \nu_\mu$) can yield highly polarized beams, that is, with average polarization $\langle P_\mu \rangle \simeq -1$. Here, $\theta$ is defined as the angle between the polarization vector of the decaying $\mu^+$ and the momentum of the outgoing positron, hence $\cos\theta = 1$ is the direction opposite to the momentum of the incoming beam (hence, the ``backward'' direction), $\cos\theta = -1$ is the downstream direction beyond the muon stopping target (the ``forward'' direction). As one can see, the decay rate has an angular dependence if $C^V_{\mu e}$ and $C^A_{\mu e}$ are both non-zero. In particular, this is the case for ALPs exclusively coupling to LH leptons (that is, to a $V-A$ current, for which $C^V_{\mu e} = - C^A_{\mu e}$) and similarly for ALPs only interacting with RH leptons (i.e.~a $V+A$ current, $C^V_{\mu e} = C^A_{\mu e}$), as following from the definition of chiral projection operators, $P_{R,L} = \frac{1\pm \gamma_5}{2}$, applied to Eq.~\eqref{eq:ALP-mue}.
For $V\pm A$ ALPs, the positron angular distribution is then
\begin{align}
 \frac{{\rm d} \Gamma(\mu^+\to e^+ a)}{{\rm d} \cos\theta} \simeq \frac12 \Gamma(\mu^+\to e^+ a)
 \left[1 \pm P_\mu \cos\theta \right]\,,
 \label{eq:VpmA}
\end{align}
implying that the signal from a polarized beam (with $\langle P_\mu \rangle \simeq -1$) is peaked in the forward or backward direction for $V+A$ or $V-A$ ALPs. Noteworthy, these directions lie on the muon beam axis, corresponding to blind spots at the MACE detector -- the ECAL acceptance being $\theta\in[28.9^\circ,151.2^\circ]$. In order to maximize the signal acceptance for $V\pm A$ ALPs, we consider the possibility of rotating the muon spin by means of a Wien Filter, as discussed in the next section.

Because of the $V-A$ nature of the SM charged-current interactions, the Michel positron spectrum (that is, the SM background) also features a similar anisotropy:
\begin{align}
 \frac{{\rm d^2} \Gamma(\mu^+\!\to e^+ \nu_e \bar \nu_\mu)}{{\rm d} x \,{\rm d} \cos\theta}\! \simeq \Gamma_\mu
 \left[(3-2x) -\! P_\mu (2x-1)\cos\theta \right]x^2\,,
\end{align}
where $\Gamma_\mu$ is the total muon decay width (at leading order, $\Gamma_\mu = m_\mu^5 G_F^2 / (192\pi^3)$) and $x \equiv 2 E_e / m_\mu$ is the energy fraction of the positron, defined such that $x=1$ is the kinematic endpoint of the distribution. For a polarized beam, in particular, the Michel positron spectrum goes to zero in the forward direction ($\cos\theta=-1$) at the kinematic endpoint. This is precisely where the signal for an ultralight ALP appears, as shown in Eq.~\eqref{eq:peakE}, unless the ALP only couples to a current structure of $V-A$. In the latter case, the signal vanishes in the forward direction as a similar feature of backgrounds.
This property of the Michel spectrum was leveraged by the Jodidio et al.~experiment~\cite{Jodidio:1986mz} to tame the SM backgrounds and obtain an excellent sensitivity to isotropic (i.e.~with $C^V_{\mu e}=0$ or $C^A_{\mu e}=0$) and $V+A$ ALPs.

For an ultralight ALP, the positron line lies close to the Michel endpoint, which also serves to constrain the energy scale and the resolution. If the ALP rate and the response parameters are fitted simultaneously, their values become strongly correlated when the line shape signal overlaps with the edge, introducing systematic uncertainties. Section~\ref{sec:systematics} examines two control samples that could provide additional constraints on the response: an angular region in the spin-rotated data and a short run with a depolarized target.

\section{Experimental Setup}
\label{sec:detector}

As mentioned in the introduction, the MACE experiment~\cite{Zhao:2023plv, Bai:2024skk, Chen:2024jmg, Lu:2025col} is a  next-generation LFV experiment, whose ultimate goal is to search for $M \to \bar{M}$ conversion with a sensitivity several orders of magnitude beyond the current limit~\cite{Willmann:1998gd} -- see also~\cite{Chen:2026tdg} for a recent experimental review on muonium physics. MACE is designed as a staged program. The MACE Phase-I will exploit the intense surface muon beam available at the CiADS (China initiative Accelerator Driven System) facility~\cite{Cai:2023caf} to perform a suite of rare muon decay measurements, including searches for $\mu^+ \to e^+ \gamma\gamma$, $M \to \gamma\gamma$, and the LFV ALP decays considered in this study, while functioning as a technology demonstrator for the full Phase-II apparatus.

In the Phase-I, MACE intends to employ a surface muon beam with a characteristic momentum $p_\mu \simeq 29.8$~MeV/$c$ ($\beta \simeq 0.27$) and an expected rate of $\mathcal{O}(10^7)~\mu^+$/s, corresponding to an integrated sample of $N_\mu=10^{14}$ events detected by the ECAL over a run period of approximately one year~\cite{Cai:2023caf}. For the $\mu^+\to e^+a$ search, we propose a triggerless data acquisition scheme in which positrons are reconstructed online, and energies and emission angles of reconstructed positrons are used to fill three-dimensional histograms in $(E_e,\theta,\phi)$ during data taking.
\begin{figure}[t]
 \centering
 \includegraphics[width=1\linewidth]{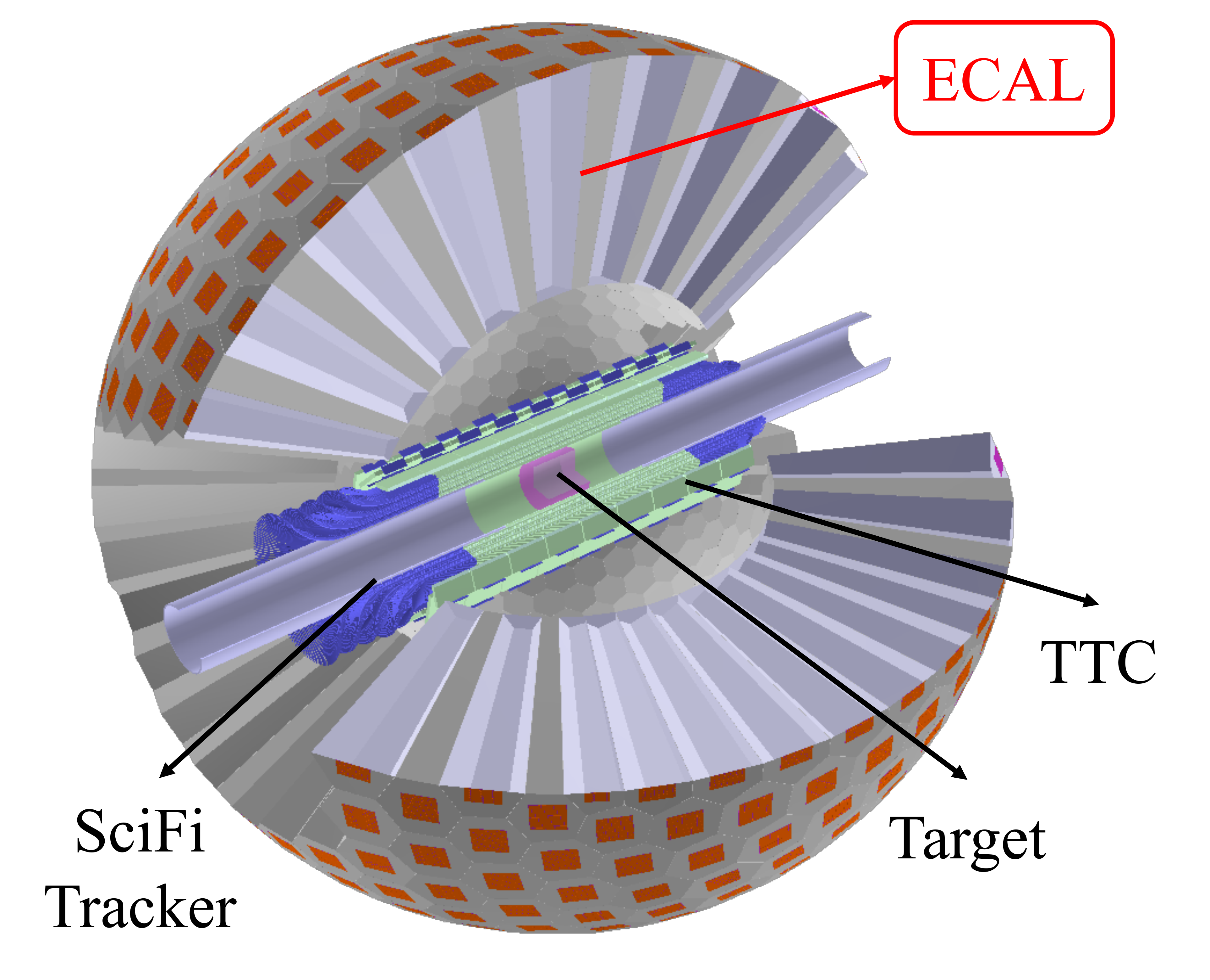}
 \caption{View of the MACE Phase-I detector. The ECAL, highlighted by the red outline, is the detector component employed in the present analysis.}
 \label{fig:detector}
\end{figure}

The Phase-I detector, illustrated in Fig.~\ref{fig:detector}, is a composite spectrometer built around a thin stopping target in the shape of a tilted elliptical disk. It consists of three subdetector layers. The innermost is a scintillating fiber (SciFi) tracker surrounding the target region, the intermediate is a Tiled Timing Counter (TTC) layer for precise timing measurements, and the outer is the ECAL. The ECAL features a Class~I geodesic polyhedron GP(8,0) tiling with approximately 630 crystals distributed over 126 rings, providing a solid angle coverage of 87.6\% of $4\pi$~\cite{Chen:2024jmg}. The full detector is designed to provide simultaneous energy, timing, and tracking information for positrons and photons emerging from the target. Among the detectors planned for MACE Phase-I, the ECAL is well suited to the light ALP search because it can measure both the energy and emission angles of each positron. We therefore base our detector simulation and sensitivity analysis on the ECAL alone. Although its energy resolution is expected to be poorer than that of the dedicated magnetic spectrometers used in previous searches~\cite{Jodidio:1986mz,Bayes:2014lxz}, the large projected event sample and the joint analysis of energy and angular distributions will give MACE competitive sensitivity to $\mu^+ \to e^+ a$.

The ECAL response is described by a Crystal Ball function,
developed to model the energy response of the Crystal Ball
detector~\cite{Gaiser:1982yw}. It consists of a Gaussian core
smoothly joined to a tail that follows a power law at lower energies.
The core center $\mu(E)$ gives the peak position of the reconstructed
energy distribution, and $\sigma(E)$ describes its width:
\begin{equation}
\mu(E)=x_1E+x_0\,,\qquad \sigma(E)=c_2E^2+c_1E+c_0\,,
\label{eq:response}
\end{equation}
where $E$ is the true positron energy in MeV.
The parameter $\alpha>0$ sets the transition to the tail at
$\mu(E)-\alpha\sigma(E)$, while $n$ is the exponent of the power law.
At $E=52.83$~MeV, the core width is $\sigma\simeq1.73$~MeV,
corresponding to $\sigma/E\simeq3.27\%$.
The seven response parameters and their uncertainties are determined
from a calibration using simulated monoenergetic positrons.
Table~\ref{tab:response} lists their central values and uncertainties,
which define the Gaussian priors used in the fit.

\begin{table}[t]
 \centering
 \caption{ECAL response model coefficients and the errors used in the fit.}
 \label{tab:response}
 \footnotesize
 \setlength{\tabcolsep}{10pt}
 \renewcommand{\arraystretch}{1.25}
 \begin{tabular}{ccc}
 \hline
 \hline
 Parameter & Central value & Error \\
 \hline
 $x_1$ (peak slope) & $1.001$ & $0.002$ \\
 $x_0$ (peak offset) [MeV] & $-0.03$ & $0.04$ \\
 $c_2$ ($\sigma$ quad.) [MeV$^{-1}$] & $-7\times10^{-5}$ & $4\times10^{-5}$ \\
 $c_1$ ($\sigma$ lin.) & $0.025$ & $0.003$ \\
 $c_0$ ($\sigma$ const.) [MeV] & $0.60$ & $0.04$ \\
 $\alpha$ (Crystal Ball tail) & $0.65$ & $0.02$ \\
 $n$ (Crystal Ball tail) & $11$ & $2$ \\
 \hline
 \hline
 \end{tabular}
\end{table}

A key challenge of searches for $\mu^+ \to e^+ a$ with polarized muons stems from the dependence of the positron angular distribution on the coupling chirality. For $V+A$ and $V-A$ couplings, the signal peaks in the forward and backward directions, respectively. These directions lie along the beam pipe openings, which are the geometric blind spots of the detector. To alleviate this problem, we propose rotating the muon spin with a Wien Filter installed in the upstream muon beamline.

\begin{figure}[htbp]
 \centering
 \includegraphics[width=\columnwidth]{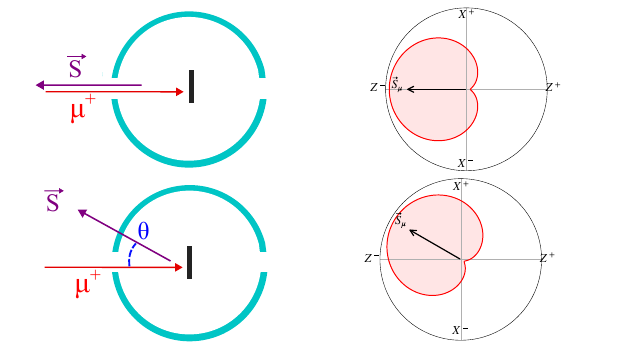}
 \caption{Illustration of the muon spin rotation strategy for a {$V-A$} signal: the rotation shifts the peak positron emission away from the detector's geometric gaps.}
 \label{fig:rotation}
\end{figure}

This geometric limitation and the principle of spin rotation are illustrated in Fig.~\ref{fig:rotation} using the $V-A$ coupling scenario as an example. In the standard beam configuration (Fig.~\ref{fig:rotation}, top), the muon beam travels along the $Z^+$ direction, and the naturally polarized surface muons have their initial spin $\vec{S}$ pointing toward $Z^-$. For a $V-A$ signal the positrons are emitted mostly along the muon spin direction and peak in the $Z^-$ direction, so the maximum of the signal distribution falls inside the dead cone adjacent to the beam pipe of the detector. By applying the Wien Filter (Fig.~\ref{fig:rotation}, bottom), the muon spin is rotated by an angle $\theta$ toward the $X^+$ axis. This rotation correspondingly tilts the entire angular distribution of the signal, steering the maximum emission region away from the $Z$-axis blind spots and safely into the sensitive region of the detector.

A Wien Filter employs orthogonal electric and magnetic fields, both perpendicular to the beam axis, to rotate the muon spin in flight while preserving the beam trajectory~\cite{Cawley:2025qth}. For a muon traveling along $\hat{z}$ through electric field $\vec{E} = E\,\hat{x}$ and magnetic field $\vec{B} = B\,\hat{y}$, the Lorentz force vanishes to first order when $\vec{E}+\vec{v}\times\vec{B}=0$, which for these directions reduces to the velocity matching condition
\begin{equation}
v \, B_{\rm int} = E_{\rm int}
\label{eq:wien_match}
\end{equation}
where $B_{\rm int}$ and $E_{\rm int}$ are the integrated magnetic flux density and transverse voltage along the beam axis. While the beam trajectory is preserved, the muon spin precesses about the $\hat{y}$ axis; for the positive muon, the sense is such that the initial spin $-Z$ rotates toward $+X$. Accounting for relativistic kinematics and the muon $g$-factor $g_\mu \simeq 2.002$, the integrated magnetic flux density required to achieve a rotation angle $\theta_{\rm rot}$ is~\cite{Cawley:2025qth}
\begin{equation}
B_{\rm int} = \frac{2\,\theta_{\rm rot}\, R \, \gamma}{g_\mu}\,,
\label{eq:wien_Bint}
\end{equation}
where $R = p_\mu / e$ is the magnetic rigidity and $\gamma$ is the Lorentz factor. A Wien Filter for muon spin rotation has been operated at the PSI High Magnetic Field $\mu$SR beamline~\cite{Vrankovic:2012mla}, and an analogous device is under development for the ISIS Super-MuSR beamline~\cite{Cawley:2025qth}.

For the MACE Phase-I detector, a baseline spin rotation of $\theta_{\rm rot} = 60^\circ$ can shift the angular region rich in signal away from the beam axis and into the ECAL sensitive region. With $p_\mu \simeq 29.8$~MeV/$c$ ($\beta \simeq 0.27$, $\gamma \simeq 1.04$), Eq.~(\ref{eq:wien_Bint}) gives $B_{\rm int} \simeq 108$~mT$\cdot$m, and the matching transverse voltage from Eq.~(\ref{eq:wien_match}) is $E_{\rm int} \simeq 8.8$~MV.

To assess the feasibility of muon spin rotation at MACE, a realistic Wien Filter model was constructed and simulated. The model assumes a length of 3.2~m with a $\Phi300$ aperture and an electrode spacing of 400~mm. The electromagnetic fields were computed using COMSOL~\cite{COMSOL}, yielding a magnetic field on the beam axis of $B \simeq 34.5$~mT and an electric field of $E \simeq 2.7$~MV/m, corresponding to a voltage difference of 1.08~MV between the electrodes.

The resulting field maps were then imported into G4BL for spin transport tracking~\cite{Roberts:2008G4beamline}. With an initial polarization vector $\vec{P}_\mu = (0,\,0,\,-1)$ and a beam with an RMS spot size of 20~mm, the polarization vector at the filter exit is found to be $\vec{P}_\mu \simeq (0.88,\,0,\,-0.47)$, corresponding to a rotation angle of $\theta_{\rm rot} \simeq 61.6^\circ$ and a polarization retention of 99.5\% ($P_\mu \simeq 0.995$). The spin transport efficiency for this configuration is approximately 0.58. Reducing the beam spot size to $\sigma = 3$~mm improves the efficiency to 0.93 with negligible change in the other quantities.

While a rotation of $\sim 60^\circ$ is achievable in simulation, the required electric field of 2.7~MV/m lies at the upper end of the range quoted for the MuH2 Wien Filter in the IMPACT technical design report~\cite{Aeschbacher:2025}, and therefore poses an engineering challenge associated with the high voltage that must be addressed in the filter design. We adopt $\theta_{\rm rot} = 60^\circ$ as the baseline configuration of the present analysis, since the $60^\circ$ rotation is the directly simulated operating point and retains most of the sensitivity gain provided by spin rotation, as quantified in Section~\ref{sec:systematics}. The corresponding Wien Filter parameters are summarized in Table~\ref{tab:wien}, where the 30$^\circ$ column gives a more conservative alternative that requires substantially lower fields at the cost of a weaker expected sensitivity.

\begin{table}[t]
\centering
\caption{Wien Filter parameters for the MACE Phase-I baseline ($\theta_{\rm rot} = 60^\circ$, directly simulated) and the more conservative alternative ($\theta_{\rm rot} = 30^\circ$, scaled from the simulation). The quoted values are central values on the beam axis. The 30$^\circ$ column is shown for reference and is not used in the present analysis.}
\label{tab:wien}
\footnotesize
\setlength{\tabcolsep}{10pt}
\renewcommand{\arraystretch}{1.25}
\begin{tabular}{lcc}
\hline
\hline
Parameter & $\theta_{\rm rot} = 60^\circ$ & $\theta_{\rm rot} = 30^\circ$ \\
\hline
Effective length $L$ & 3.2 m & 3.2 m \\
Aperture diameter & 300 mm & 300 mm \\
Electrode spacing & 400 mm & 400 mm \\
Magnetic field $B$ (central) & 34.5 mT & $\sim 17$ mT \\
Electric field $E$ & 2.7 MV/m & $\sim 1.3$ MV/m \\
Electrode voltage difference & 1.08 MV & $\sim 0.53$ MV \\
Polarization retention & $\simeq 99.5\%$ & $\simeq 99.5\%$ \\
\hline
\hline
\end{tabular}
\end{table}

\begin{figure*}[t]
 \centering
 \includegraphics[width=0.48\textwidth]{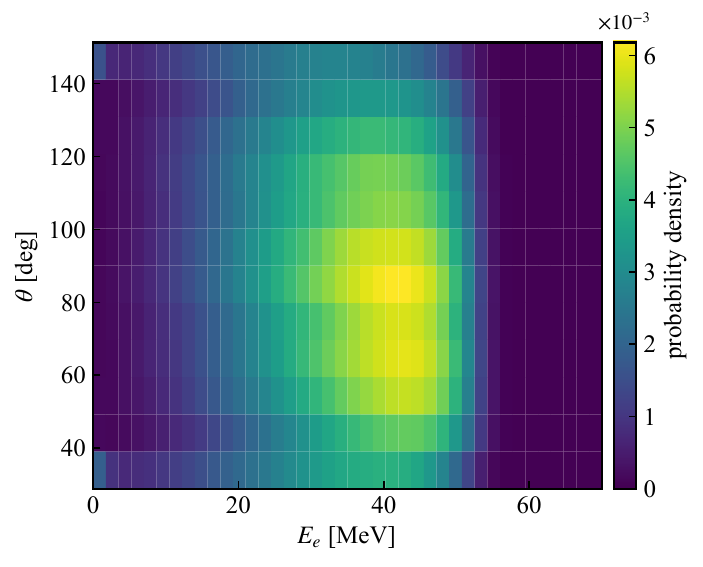}
 \includegraphics[width=0.48\textwidth]{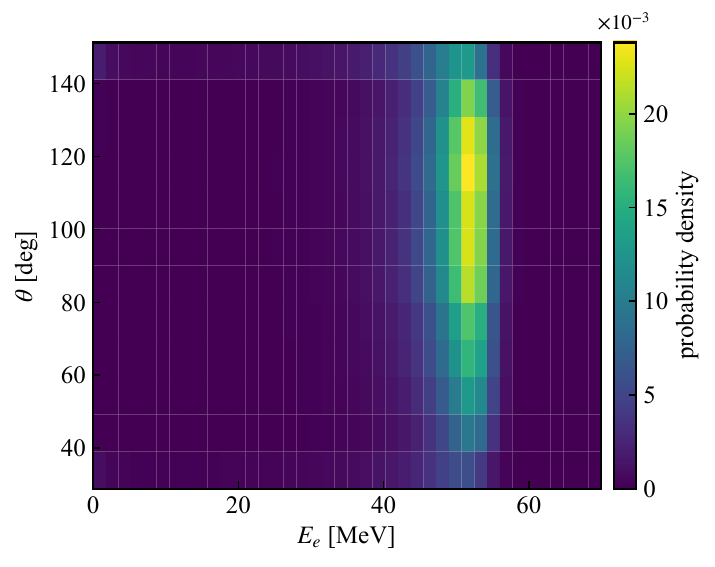}
 \caption{Reconstructed energy and polar angle distributions of the Michel background (left) and the $V+A$ signal (right) at $m_a\simeq0$ and with the detector response included. The azimuthal angle is summed over.}
 \label{fig:pdfs}
\end{figure*}

\section{Analysis Method}
\label{sec:analysis_strategy}

We use MACESW, the Geant4-based offline software framework for MACE, to
simulate energy deposits in the detector for both signal and background events. The initial muons decay at rest and are uniformly distributed across a tilted elliptical stopping target. The beam polarization is taken as $95\%$~\cite{Cai:2023caf} and kept fixed in the present analysis.\footnote{The beam simulation does not yet provide an uncertainty for the polarization. Earlier simulation studies showed little change in the sensitivity for polarization values above $90\%$.}

Given that the CiADS muon beam is expected to have a high purity (with beam contaminants $<1\%$)~\cite{Cai:2023caf}, and considering that the Michel decay overwhelmingly dominates the positron spectrum, we take the Michel decay as the sole physical background in this analysis. Both the two-body signal and the Michel background events are generated with our custom event generators. These simulated and reconstructed events are then used to construct the PDFs for the subsequent likelihood evaluation.

With the baseline configuration $\theta_{\rm rot}=60^\circ$ established above, we define the reconstructed positron angles $(\theta,\phi)$ about the fixed beam axis $+Z$, with $\phi=0$ toward $+X$. Here $\theta$ is measured from the beam axis and differs from the angle in the spin frame in Eq.~\eqref{eq:VpmA}.

After a rotation of $\theta_{\rm rot}$ from $-Z$ to $+X$, the angular dependence on the spin is proportional to $\sin\theta_{\rm rot}\sin\theta\cos\phi-\cos\theta_{\rm rot}\cos\theta$. If we keep the beam axis as the polar axis and use only $\theta$ as the angular dimension to analyze, the $\sin\theta_{\rm rot}\sin\theta\cos\phi$ term is lost when summing over $\phi$. If instead we use the rotated spin direction as the polar axis (transfer $\theta'$ to $\theta'$), the corresponding $\phi'$ dependence of the signal distribution disappears, but the blind spots remain along the original beam axis, breaking the symmetry in $\phi'$.

We therefore use a three-dimensional binned profile likelihood in
$(E,\theta,\phi)$, where $E$ is the reconstructed positron energy.
To obtain the reconstructed energy spectrum, we convolve the simulated
ECAL energy-deposit distribution with the Crystal Ball response function
specified in Table~\ref{tab:response}. Each signal or background template
is built from an initial sample of approximately $9\times10^5$ simulated
events and uses a $40\times12\times36$ grid in $(E,\theta,\phi)$.
The templates incorporate the ECAL acceptance, including the beam pipe
openings along the beam axis. Because the convolution depends on the
response parameters, varying them changes the template shapes. We treat
these parameters as nuisance parameters and profile over them in the
likelihood to account for uncertainty in the ECAL response.

The left panel of Fig.~\ref{fig:pdfs} shows the Michel background, and the right panel shows the signal for a $V+A$-coupled ALP with $m_a\simeq 0$. Both panels show the three-dimensional templates projected onto the $(E,\theta)$ plane by summing over $\phi$. The projections show clear differences between the signal and background in both the energy spectra and the $\theta$ distributions. Near the beam pipe openings, reduced cluster reconstruction efficiency and increased energy leakage distort the distributions at the edges of the $\theta$ range.

For a light ALP, the positron line from $\mu^+\to e^+a$ approaches the Michel endpoint. The separation is $\Delta E_e=m_a^2/(2m_\mu)$, and for $m_a\lesssim m_\mu\sqrt{\delta p_e/p_e}$ (or with $\delta E_e/E_e$ for a calorimeter) the line overlaps the edge after detector smearing. A fit can determine the ALP rate and response coefficients simultaneously, but changes in the energy scale or resolution can partly mimic the signal in this regime, creating strong correlations and reducing sensitivity~\cite{Calibbi:2020jvd}. We therefore profile the ECAL response parameters as constrained nuisance parameters to assess how finite calibration precision affects the projected sensitivity.

Writing the seven coefficients as $a_k=a_{k,0}+\delta a_k z_k$, where $\delta a_k$ is the reference width of Table~\ref{tab:response}, the response vector is $\mathbf a=\mathbf a_0+D\mathbf z$ with $D=\mathrm{diag}(\delta a_1,\dots,\delta a_7)$ and $\mathbf z\sim\mathcal N_7(0,R)$, where $R$ describes the correlations of the response coefficients. 
The likelihood reads
\begin{equation}
\begin{aligned}
\lambda_i&=(1+\kappa)\,[s\,p_i(\mathbf z)+b\,q_i(\mathbf z)]\,,\\
\mathcal L&=\prod_i \mathrm{Pois}(n_i\mid\lambda_i)\;
\mathcal N(\mathbf z;0,R)\;\mathcal N(\kappa;0,\sigma_\kappa^2)\,,
\end{aligned}
\label{eq:likelihood}
\end{equation}
where $p_i(\mathbf z)$ and $q_i(\mathbf z)$ are the signal and Michel templates normalized to unity, $s$ is the signal yield, $b$ the free Michel yield, and $\kappa$ a relative normalization correction, defined by writing the total normalization as $1+\kappa$, with a Gaussian prior of width $\sigma_\kappa=0.05$ centered at zero. The parameter $s$ is the only parameter of interest. At fixed $s$ we profile the nine nuisance parameters, namely the free Michel yield $b$, the relative normalization $\kappa$ and the seven response coefficients. Eight of them are constrained. In this experiment, the beam monitors constrain the total muon count rate rather than the Michel background yield alone. The constraint is therefore applied to $\kappa$, so that the factor $(1+\kappa)$ multiplies both the signal and Michel templates.

\begin{figure}[t]
 \centering
 \includegraphics[width=0.48\textwidth]{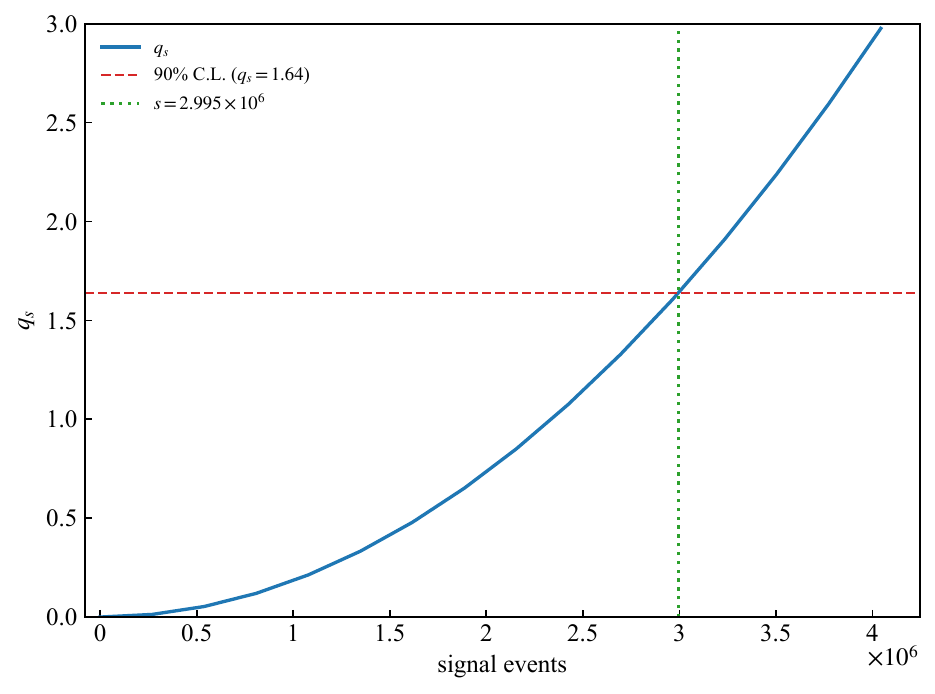}
 \caption{Profile likelihood test statistic $q_s$ versus the nominal signal yield for the $V+A$ coupling at $\theta_{\rm rot}=60^\circ$ and $m_a\simeq0$. The dashed line marks the 90\% C.L.\ threshold.}
 \label{fig:chi2_scan}
\end{figure}

To obtain the expected sensitivity free of statistical fluctuations we generate, for each rotation angle, an Asimov data set containing background only $n_i=N_\mu\,q_i(0)$, where $q_i(0)$ is the nominal Michel template at that angle and $N_\mu=10^{14}$ is the number of events detected by the ECAL. We test the signal hypothesis with the profile likelihood ratio
\begin{equation}
q_s=-2\ln
\frac{\mathcal{L}(s,\hat{\hat{b}}_s,\hat{\hat\kappa}_s,\hat{\hat{\mathbf z}}_s)}
{\mathcal{L}(0,\hat{b},\hat\kappa,\hat{\mathbf z})}\,,
\label{eq:qs}
\end{equation}
where the parameters with double hats are profiled at fixed signal yield $s$ and those with single hats are obtained in the fit to background only. The 90\% C.L.\ upper limit is the value of $s$ for which $q_s$ reaches $1.28^2 \simeq 1.64$. This is illustrated in Fig.~\ref{fig:chi2_scan} for the $V+A$ case with $m_a\simeq0$ and $\theta_\text{rot} = 60^\circ$, where the value $q_s = 1.64$ corresponds to $s=3.0\times10^6$ events, that is, $\mathrm{BR}(\mu^+\to e^+a)=3.0\times10^{-8}$.

\section{Sensitivity and Systematic Uncertainty Analysis}
\label{sec:systematics}

\begin{figure}[t]
 \centering
 \includegraphics[width=0.48\textwidth]{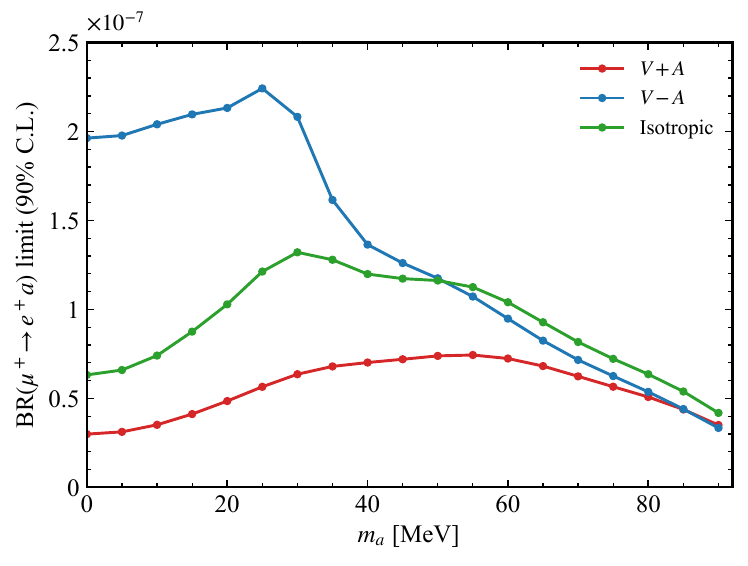}
 \caption{Projected 90\% C.L.\ upper bound on $\mathrm{BR}(\mu^+\to e^+a)$ versus the ALP mass at $\theta_{\rm rot}=60^\circ$ for the three coupling scenarios.}
 \label{fig:limits_vs_mass}
\end{figure}

The resulting 90\% C.L.\ upper limits for $\theta_{\rm rot}=60^\circ$ and $m_a\simeq0$ are collected in Table~\ref{tab:limits}. Figure~\ref{fig:limits_vs_mass} shows these limits at the baseline $\theta_{\rm rot}=60^\circ$ as a function of $m_a$. All three curves are non-monotonic: they rise from $m_a\simeq0$ to a broad maximum (near 30~MeV for the isotropic coupling, 55~MeV for $V+A$, and 25~MeV for $V-A$) and then fall. At 90~MeV the three limits are $4.2\times10^{-8}$, $3.5\times10^{-8}$ and $3.3\times10^{-8}$, within about 30\% of one another; the $V-A$ limit falls most steeply between 25 and 45~MeV.

\begin{table}[t]
 \centering
 \caption{Projected 90\% C.L.\ upper limits on $\mathrm{BR}(\mu^+\to e^+a)$ for $\theta_{\rm rot}=60^\circ$, $m_a\simeq0$ and $N_\mu=10^{14}$ events detected by the ECAL. In the third column, we show the corresponding lower limits on the NP scale $f_a$ using Eq.~\eqref{eq:faLimit} and setting: $C^A_{\mu e} =1$, $C^V_{\mu e} =0$ or $C^A_{\mu e} =0$, $C^V_{\mu e} =1$ (isotropic case), $C^A_{\mu e} =C^V_{\mu e} =1$ ($V+A$ case), $C^A_{\mu e} = -C^V_{\mu e} =1$ ($V-A$ case).}
 \label{tab:limits}
 \setlength{\tabcolsep}{9pt}
 \renewcommand{\arraystretch}{1.25}
 \begin{tabular}{ccc}
 \hline
 \hline
 Coupling & Limit on $\mathrm{BR}$ & Limit on $f_a$ [GeV] \\
 \hline
 Isotropic & $< 6.3 \times 10^{-8}$ & $>1.8 \times 10^{10}$ \\
 $V+A$ & $<3.0 \times 10^{-8}$ & $>3.6 \times 10^{10}$ \\
 $V-A$ & $<2.0 \times 10^{-7}$ & $>1.4 \times 10^{10}$ \\
 \hline
 \hline
 \end{tabular}
\end{table}

The $V+A$ scenario yields the strongest bound for a practically massless ALP because, after spin rotation, its angular distribution is the most strongly anti-correlated with that of the Michel background, a shape difference that the 3D likelihood exploits. For $V-A$ couplings, the two angular distributions are similar near the endpoint; after profiling the response as nuisance parameters, the discrimination between the $V-A$ signal and the Michel background is further reduced. As $m_a$ increases, the signal peak moves away from the endpoint, the response deformation becomes less able to mimic the signal, and the $V-A$ limit improves considerably.

The limits are shown for $m_a$ up to 90~MeV. The lowest calibration input corresponds to a deposited energy of 10~MeV; at $m_a=90$~MeV only a small fraction of the signal falls below this energy. The cutoff is therefore a presentational choice and not a physical boundary.

\begin{figure*}[t]
 \centering
 \subfloat[{Isotropic case}]{\includegraphics[width=0.32\textwidth]{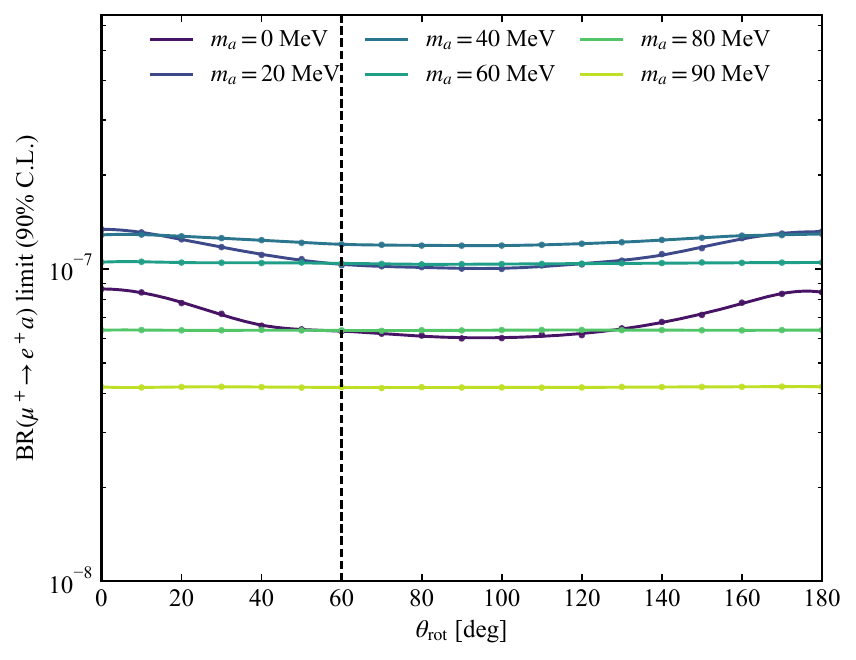}}\hfill
 \subfloat[{$V+A$ case}]{\includegraphics[width=0.32\textwidth]{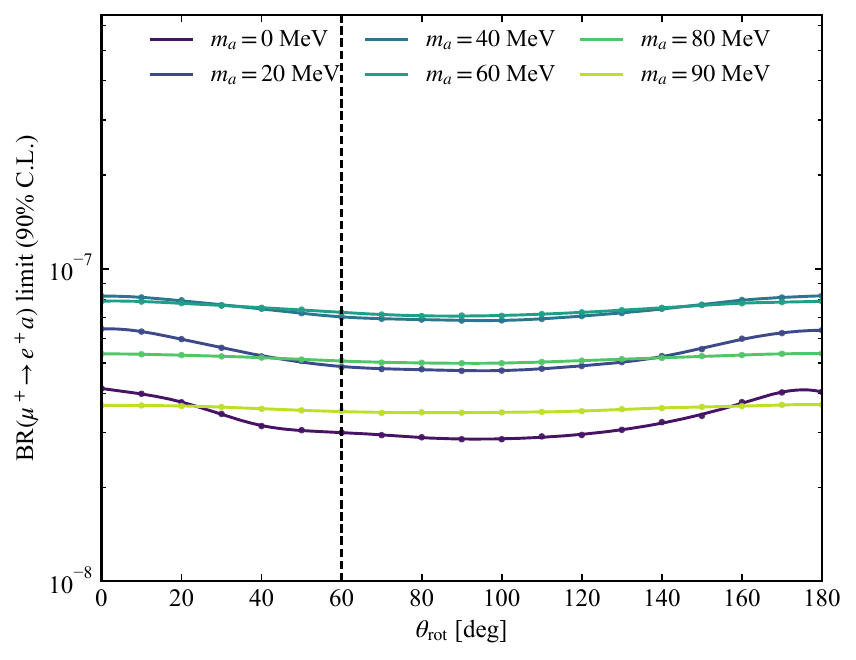}}\hfill
 \subfloat[{$V-A$ case}]{\includegraphics[width=0.32\textwidth]{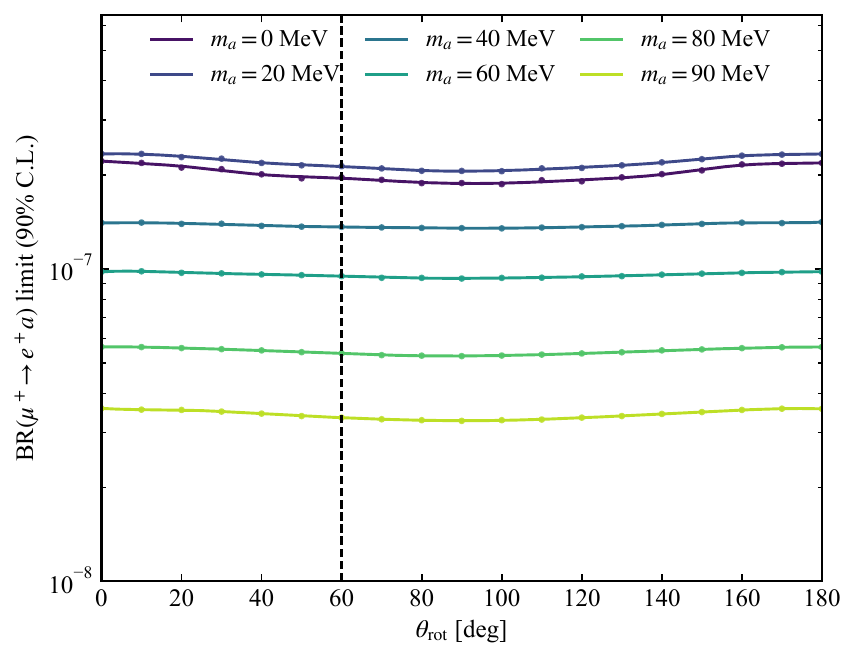}}
 \caption{Panels (a), (b) and (c) show the projected 90\% C.L.\ upper bound versus the spin rotation angle for the isotropic, $V+A$ and $V-A$ coupling cases, respectively, for different choices of the ALP mass. The vertical dashed line marks the baseline $\theta_\text{rot}=60^\circ$.}
 \label{fig:theta_rot}
\end{figure*}

The sensitivity gain from the proposed spin rotation can be quantified as $G=1-\mathrm{BR}(\theta_\text{rot})/\mathrm{BR}(0^\circ)$, where $\mathrm{BR}$ denotes the 90\% C.L.\ upper limit at the corresponding angle. At $m_a\simeq0$ the bounds improve by $27\%$ (isotropic), $28\%$ ($V+A$) and $11\%$ ($V-A$) at $\theta_\text{rot}=60^\circ$, and by $31\%$, $31\%$ and $15\%$ at $90^\circ$. Notice that, for the isotropic benchmark, the spin rotation only affects the Michel background and the sensitivity gain is arguably due to a larger number of background events falling into the blind spots of the detector before spin rotation. On the other hand, the $V-A$ case gain is small because the angular distribution of this scenario follows that of the Michel background near the kinematic endpoint. For the $V+A$ and isotropic cases the dependence is broad between $60^\circ$ and $90^\circ$, and the baseline $60^\circ$ retains most of the available improvement. Figure~\ref{fig:theta_rot} shows the dependence of the projected limits on the rotation angle for selected ALP masses, $m_a=0,\,20,\,40,\,60,\,80$ and $90$~MeV.

The effect of the response freedom is isolated by comparing two treatments of the response. In the baseline analysis, the seven coefficients are treated as nuisance parameters with Gaussian priors and profiled together with the Michel yield $b$ and the relative normalization $\kappa$, as in Eq.~(\ref{eq:likelihood}). In the fixed treatment the seven coefficients are held at their central values, i.e.~$\mathbf z=0$, so that the likelihood reduces to
\begin{equation}
\begin{aligned}
\lambda_i^{\mathrm{fixed}}&=(1+\kappa)\,[s\,p_i(0)+b\,q_i(0)]\,,\\
\mathcal L_{\mathrm{fixed}}&=\prod_i \mathrm{Pois}(n_i\mid\lambda_i^{\mathrm{fixed}})\,
\mathcal N(\kappa;0,\sigma_\kappa^2)\,,
\end{aligned}
\label{eq:likelihood_fixed}
\end{equation}
with only $b$ and $\kappa$ profiled. Comparing the two approaches isolates the effect of the response freedom: the ratio of the bounds measures the impact of treating the ECAL response parameters as free parameters within the calibration uncertainty, and therefore it quantifies the sensitivity loss under this treatment.

The bounds obtained under the two approaches for $\theta_{\rm rot}=60^\circ$ and $m_a\simeq0$ are collected in Table~\ref{tab:fixedprofiled}. As one can see, profiling the response coefficients weakens the bounds by factors of $1.7$, $1.2$ and $4.2$ for the isotropic, $V+A$ and $V-A$ coupling scenarios, respectively. The fit distinguishes the ALP signal from the Michel background using both the positron energy spectrum and the angular distribution. Near the Michel endpoint, variations in the ECAL response can partially mimic the spectral effect of a signal, reducing the discriminating power of the energy spectrum. The fit then relies more heavily on differences in the angular distributions. These differences remain substantial for the isotropic and $V+A$ signals, whereas the $V-A$ signal has an angular distribution closest to that of the Michel background and therefore suffers the largest loss in sensitivity.

\begin{table}[t]
 \centering
 \caption{Projected 90\% C.L.\ upper limits on $\mathrm{BR}(\mu^+\to e^+ a)$ at $\theta_{\rm rot}=60^\circ$ and $m_a\simeq 0$ for $N_\mu=10^{14}$ events detected by the ECAL. The seven ECAL response coefficients are either fixed at the central values of Table~\ref{tab:response} (second column) or treated as nuisance parameters with Gaussian priors and profiled in the fit (third column) as in Table~\ref{tab:limits}. The last column displays the ratio of the bounds resulting from the two approaches.}
 \label{tab:fixedprofiled}
 \setlength{\tabcolsep}{8pt}
 \renewcommand{\arraystretch}{1.25}
 \begin{tabular}{cccc}
 \hline
 \hline
 Coupling & Fixed & Nuisance & Ratio \\
 \hline
 Isotropic & $3.8\times10^{-8}$ & $6.3\times10^{-8}$ & $1.7$ \\
 $V+A$ & $2.5\times10^{-8}$ & $3.0\times10^{-8}$ & $1.2$ \\
 $V-A$ & $4.7\times10^{-8}$ & $2.0\times10^{-7}$ & $4.2$ \\
 \hline
 \hline
 \end{tabular}
\end{table}

Dedicated control samples could provide additional information on the ECAL response in a future measurement, further reducing the uncertainty. We describe two strategies for obtaining such samples below.

One possibility to reduce the response uncertainty is using spin rotation to select a Michel-rich angular region in order to constrain the ECAL response coefficients. Measurements of the same ECAL region at different spin rotation angles could share the same response coefficients, provided that variations between angles are controlled. A scan over spin orientations could extend this procedure to additional detector regions. This strategy is most favorable for the $V+A$ coupling, for which spin selection suppresses the signal relative to the Michel background. For a nearly massless $V-A$ ALP signal, the signal and Michel-background angular distributions near the endpoint are approximately the same, limiting the discrimination provided by spin rotation.

A complementary way to reduce uncertainty in the ECAL response is to fit the polarized search data together with a dedicated control sample of depolarized muons. Solid sulfur could serve as the stopping material for the control run~\cite{Cox:2012sul}. For the search run, high-purity aluminum or silver foils could preserve the muon polarization, as in TWIST~\cite{TWIST:2011egd}.
The joint fit would use energy spectra from the same ECAL regions in both runs, share the response coefficients across the two runs, and constrain run-to-run variations. If the signal and the Michel background respond differently to muon polarization, comparing the two samples could help distinguish a signal from a distortion of the ECAL response common to both runs. For a nearly massless $V-A$ signal, however, the signal and the Michel background have nearly the same polarization dependence near the endpoint. Comparing the two samples alone therefore cannot resolve the local degeneracy between the signal and the Michel background.

\section{Bounds on ALP Couplings}
\label{sec:discussion}

\begin{figure*}[!t]
\centering
\includegraphics[width=0.7\textwidth]{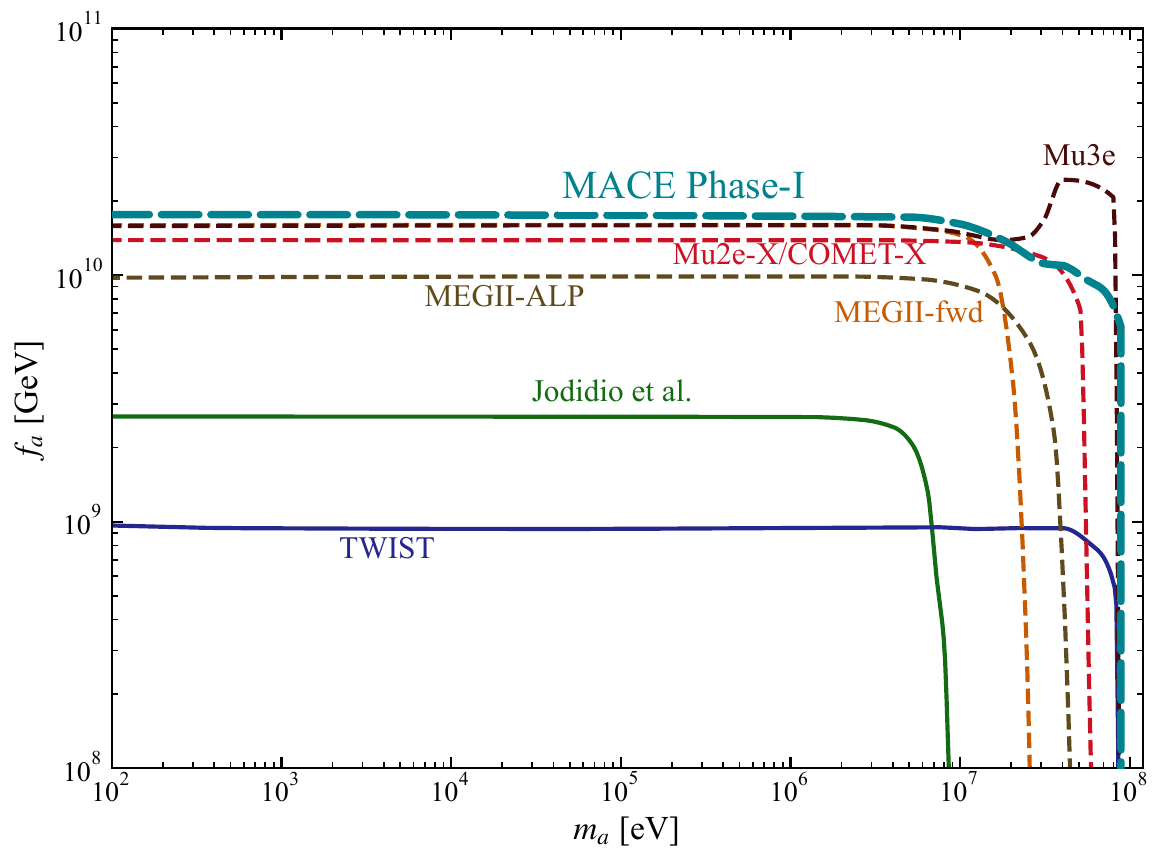}
\caption{Projected 90\% C.L.\ sensitivity to the ALP decay constant $f_a$ of the proposed MACE Phase-I search for $\mu^+\to e^+a$ with $a$ being an isotropic ALP (with $C^A_{\mu e} =1$, $C^V_{\mu e} =0$ or $C^A_{\mu e} =0$, $C^V_{\mu e} =1$), compared with published limits and future projections. See main text for details.}
 \label{fig:faplane}
\end{figure*}

The prospective limits on $\mathrm{BR}(\mu^+\to e^+a)$ obtained in the previous sections can be translated into projected bounds on the LFV couplings of the ALP through the expression in Eq.~(\ref{eq:BRmue}). In particular, one can obtain lower limits on the ALP decay constant using the following expression:
\begin{equation}
f_a > \frac{\sqrt{|C^V_{\mu e}|^2+|C^A_{\mu e}|^2}}{8}\,
\sqrt{\frac{m^3_\mu}{\pi\,\Gamma_\mu^{\text{tot}}\,\mathrm{BR}_{\text{up}}(m_a)}}
\left(1-\frac{m_a^2}{m_\mu^2}\right),
\label{eq:faLimit}
\end{equation}
where $\mathrm{BR}_{\text{up}}(m_a)$ is the upper limit on the branching ratio obtained for a given ALP mass, as shown in Fig.~\ref{fig:limits_vs_mass}.

Figure~\ref{fig:faplane} shows the resulting projected bound in the $(m_a,f_a)$ plane as a thick dashed cyan line, for the case of an isotropic ALP with the dimensionless couplings in Eq.~\eqref{eq:ALP-Lag} set to $C^A_{\mu e} =1$, $C^V_{\mu e} =0$ or $C^A_{\mu e} =0$, $C^V_{\mu e} =1$.\footnote{One can also set a limit on the effective LFV scale introduced in~\cite{Feng:1997tn} and defined as $F_{\mu e}\equiv 2f_a/\sqrt{|C^V_{\mu e}|^2+|C^A_{\mu e}|^2}$, corresponding to $F_{\mu e}=2f_a$ for our benchmark.}
Solid lines show the limits for the same isotropic ALP scenario that were obtained by Jodidio et al.~\cite{Jodidio:1986mz} and TWIST~\cite{Bayes:2014lxz}, while the other dashed lines correspond to the projections of proposed searches or modified experimental setups at running and upcoming experiments: MEGII-fwd~\cite{Calibbi:2020jvd}, MEGII-ALP~\cite{Jho:2022snj}, Mu3e~\cite{Perrevoort:2018ttp}, and Mu2e-X/COMET-X~\cite{Hill:2023dym}. Limits or projections reported at the 95\% C.L.\ in the original references are converted to 90\% C.L.\ for consistency. 

The figure does not display limits based on the ALP interactions with electrons from astrophysical observations, whose relative importance compared to LFV searches is model-dependent -- cf.~the detailed discussion in~\cite{Calibbi:2020jvd}. On the other hand, bounds from supernova explosion/neutron-star cooling on the same LFV ALP interactions of interest here~\cite{Calibbi:2020jvd,Zhang:2023vva,Li:2025beu,Huang:2025rmy,Huang:2025xvo} are weaker than the current laboratory constraints, as long as $\mu^+ \to e^+ a$ is kinematically allowed, that is, $m_a < m_\mu - m_e$. Other effects induced
by muon-electron ALP couplings -- other LFV muon decays, muonium to antimuonium conversion, non-standard contributions to muon and electron magnetic and electric dipole moments~\cite{Cornella:2019uxs,Bauer:2019gfk,Endo:2020mev,DiLuzio:2020oah,Bauer:2021mvw,Calibbi2024MuTRISTAN,Kumar:2026cnk,Ardu:2026vsr} -- also give subdominant constraints if $\mu^+ \to e^+ a$ is allowed and are omitted here. 

For a practically massless ALP, Figure~\ref{fig:faplane} shows that the sensitivity MACE Phase-I can achieve is above $10^{10}\,\mathrm{GeV}$ and comparable to the best future projections shown. We remind that our estimate depends on the assumed ECAL response model and a reduction of the associated systematic uncertainties would improve MACE sensitivity even further, as discussed in Section~\ref{sec:systematics}.
In any case, the displayed result makes us conclude that MACE Phase-I has the potential to reach highly competitive limits and be complementary to currently running and upcoming experiments. Clearly, a more robust comparison of different experiments would require a complete treatment of detector and calibration systematics, which is beyond the scope of the present work.

\section{Conclusions}
\label{sec:concl}

We have evaluated the sensitivity of MACE Phase-I to the LFV decay $\mu^+\to e^+a$ -- where $a$ is an invisible light ALP -- using simulated ECAL observables and a 3D binned profile likelihood analysis, in which the ECAL response is treated as a set of constrained nuisance parameters. The seven response coefficients are constrained by Gaussian priors obtained from a simulation-based calibration. In addition, we have studied the impact of a Wien Filter employed to rotate the muon polarization away from the beam axis, allowing the signal and the Michel background to be distinguished through their distributions in $(E_e,\theta,\phi)$ despite the ECAL gaps near the direction of the beam.

We found that an online search based on $N_\mu=10^{14}$ muon decays detected by the ECAL can yield 90\%~C.L.\ upper limits on the $\mathrm{BR}(\mu^+\to e^+ a)$ in the $10^{-8}-10^{-7}$ range, as displayed in Table~\ref{tab:limits} and Fig.~\ref{fig:limits_vs_mass} for our three benchmark scenarios of chirality of the ALP couplings. These limits can be translated into lower bounds on the ALP decay constant $f_a$ above the $10^{10}\,\mathrm{GeV}$ level, well beyond existing laboratory limits for all three benchmarks, and comparable to (if not better than) the expected sensitivity of other proposed search strategies at running and upcoming LFV experiments, as illustrated by the summary plot of Fig.~\ref{fig:faplane}. The projected limit on $f_a$ we obtained corresponds to one of the highest NP scales a particle physics experiment can be sensitive to.

The proposed Phase-I analysis makes use of information from the ECAL alone. Incorporating tracking from the scintillating-fiber detector and additional information from the Tiled Timing Counter in a more complete detector simulation could further improve the signal over background ratio and the projected sensitivity. That can also be achieved by implementing the mitigation strategies of the systematic uncertainties discussed in Section~\ref{sec:systematics}.

Finally, we remark that searches for other final states can probe the same LFV ALP interactions considered here without relying on a monochromatic line at the Michel edge. For instance, searching for the radiative decay $\mu^+\to e^+a\gamma$ enables one to reconstruct the missing mass from measurements of the positron and the photon~\cite{Jho:2022snj}, and the decay $\mu^+\to e^+e^-e^+a$ can do the same by leveraging the three charged tracks~\cite{Knapen:2023zgi}. Both search strategies avoid the endpoint degeneracy -- at the cost of a lower signal yield -- and, thus, would be particularly sensitive to ALPs coupling to $V-A$ currents. We leave the study of their feasibility and sensitivity in the context of the MACE experiment to future investigation.

\begin{acknowledgments}
The authors would like to thank the MACE Working Group for the valuable discussions. This work was supported by the National Natural Science Foundation of China under Grant Nos.~12347105, 12075326 and~W2611004, Guangdong Basic and Applied Basic Research Foundation under Grant No.~2025A1515010669, the Natural Science Foundation of Guangzhou under Grant No.~2024A04J6243, and Fundamental Research Funds for the Central Universities (23xkjc017) in Sun Yat-sen University. We also acknowledge support by the Munich Institute for \mbox{Astro-,} Particle and BioPhysics (MIAPbP) which is funded by the Deutsche Forschungsgemeinschaft (DFG, German Research Foundation) under Germany's Excellence Strategy--EXC-2094--390783311, and thank the organizers of the MIAPbP ``Precision Lepton Physics'' workshop for creating a stimulating discussion environment where part of this work was completed. The simulation benefited greatly from the provision of computing resources by the National Supercomputer Center in Guangzhou.
\end{acknowledgments}

\bibliographystyle{apsrev4-2}
\bibliography{main}

\end{document}